\documentclass[prd,longbibliography,twocolumn,floatfix,superscriptaddress,nofootinbib]{revtex4-2}
\usepackage{amsmath,amssymb,amsfonts,graphics,epsfig,epstopdf,color,verbatim,tabularx,multirow,appendix}
\allowdisplaybreaks
\usepackage{bm}
\usepackage{graphicx}
\usepackage{xcolor}
\usepackage{dcolumn}
\usepackage{bm}
\usepackage{xspace}
\usepackage{time}
\usepackage{booktabs}
\usepackage[colorlinks=true,allcolors=blue]{hyperref}

\usepackage{CJK}

\newcommand{\nn}{\nonumber}

\begin{document} 

\title{A Noether-Theorem Formulation of the Holographic Gravitational Anomaly}

\author{Zhe Feng}
\email{fengzhe@itp.ac.cn}
\affiliation{Institute of Theoretical Physics, Chinese Academy of Sciences, Beijing 100190, China}
\affiliation{School of Physical Sciences, University of Chinese Academy of Sciences, Beijing 100049, China}

\author{Weizhen Jia}
\email{weizhenjia@cuhk.edu.hk}
\affiliation{Department of Physics, The Chinese University of Hong Kong, Shatin, New Territories, Hong Kong, China}

\author{Jie-qiang Wu}
\email{jieqiangwu@itp.ac.cn}
\affiliation{Institute of Theoretical Physics, Chinese Academy of Sciences, Beijing 100190, China}
\affiliation{School of Physical Sciences, University of Chinese Academy of Sciences, Beijing 100049, China}

\begin{abstract}
We develop a Noether-theorem framework for deriving asymptotic charges and holographic anomalies directly from the holographically renormalized action, including the boundary Lagrangian. As an explicit realization, we apply this method to three-dimensional topological massive gravity with a general class of asymptotically AdS boundary conditions. For asymptotic diffeomorphisms preserving these boundary conditions, the associated Noether charges are generally not conserved, and their nonconservation is governed by a configuration-independent boundary 2-form depending only on the boundary metric and asymptotic symmetry parameters. This 2-form reproduces the holographic gravitational and Weyl anomalous Ward identities of the dual field theory. We further show that the variation of the Noether charges matches that of the covariant phase space charges and that the finite charges agree with those obtained from the holographic stress tensor. Thus, holographic anomalies arise directly as Noether obstructions to asymptotic charge conservation, providing a systematic method for relating renormalized actions, asymptotic charges, and anomalous Ward identities.
\end{abstract}

\maketitle

\section{Introduction}
Asymptotic symmetry analysis is a central tool in gravitational physics and holography. The covariant phase space (CPS) formalism \cite{Lee:1990nz,Wald:1993nt,Iyer:1994ys,Iyer:1995kg,Wald:1999wa} has become the standard framework for defining charges associated with asymptotic symmetries. In this approach, one constructs a presymplectic form from the Lagrangian and obtains charge variations by contracting it with vector fields on the space of solutions.

For holographic theories, however, the physically relevant action is the renormalized action, including the boundary Lagrangian required by the variational principle and by holographic renormalization. Semiclassically, its transformation under asymptotic diffeomorphisms encodes the anomalous Ward identities of the dual theory \cite{Witten:1998qj,Liu:1998bu,Henningson:1998gx,Kraus:2005zm}. Thus, a symmetry in Noether's theorem is an off-shell transformation of the bulk fields that preserves the boundary conditions and changes this action at most by boundary terms. This viewpoint is complementary to recent analyses in which boundary Lagrangians and corner terms are incorporated into the symplectic structure \cite{Hopfmuller:2018fni,Chandrasekaran:2020wwn,Chandrasekaran:2021vyu,Freidel:2021cjp,Harlow:2019yfa,Freidel:2020xyx,Freidel:2020svx,Freidel:2020ayo}. We therefore ask whether holographic anomalies can be derived directly from Noether's theorem applied to the renormalized action, and how the corresponding charges are related to CPS and stress-tensor charges. This question is particularly important when the bulk action contains noncovariant terms, for which boundary contributions and anomaly terms must be treated together.

Topological massive gravity (TMG) \cite{Deser:1981wh,Deser:1982vy} in three dimensions provides a simple setting in which these issues can be addressed explicitly. TMG supplements Einstein gravity with a gravitational Chern--Simons term, introducing a single massive graviton and parity violation. In asymptotically $\mathrm{AdS}_3$ spacetimes, the dual two-dimensional CFT has a nonvanishing chiral central charge and hence a gravitational anomaly \cite{Alvarez-Gaume:1983ihn,Li:2008dq,Maloney:2009ck,Solodukhin:2005ah,Skenderis:2009nt}. This anomaly also appears in condensed matter contexts such as the thermal Hall effect \cite{PismaZhETF.51.111,Read:1999fn,Wang:2010xh,Ryu:2010ah,Stone:2012ud}. At the same time, the gravitational Chern--Simons term is not covariant under diffeomorphisms, so the CPS current and charge acquire additional noncovariant boundary contributions \cite{Tachikawa:2006sz,Setare:2017wuj,Adami:2017phg}.

The holographic approach traditionally extracts the Weyl and gravitational anomalies of the dual CFT from the renormalized on-shell action via the boundary stress tensor \cite{Solodukhin:2005ah,Skenderis:2009nt}. This correctly reproduces the chiral central charge and anomalous Ward identities, but it does not by itself explain how these anomalies appear as obstructions to Noether charge conservation, nor does it directly relate the resulting charges to CPS charges.

In this paper we address these questions by formulating a Noether-theorem treatment of asymptotic symmetries in TMG. We work with a generalized Fefferman--Graham class of asymptotically $\mathrm{AdS}_3$ metrics, perform holographic renormalization off shell, and derive the charge associated with asymptotic diffeomorphisms. The main result is that the anomaly is captured by a configuration-independent boundary 2-form, depending only on the boundary metric and asymptotic symmetry parameters, which appears in the variation of the renormalized action, controls the failure of Noether charge conservation, and reproduces the gravitational and Weyl anomalous Ward identities. Although the explicit evaluation below is performed in TMG, the structural Noether construction relies only on the variational form of the renormalized action and the transformation of its boundary terms, and is therefore expected to apply more generally to holographic theories with anomalous boundary variations. This leads to the following results:

\noindent(i) We show that asymptotic diffeomorphisms preserving the boundary conditions are symmetries of the renormalized action in the Noether sense, i.e., they change the renormalized action off shell only by Cauchy-surface contributions and the boundary anomaly term.

\noindent(ii) We construct the corresponding Noether charges and show that their on-shell nonconservation is governed by this configuration-independent boundary term. Thus the holographic Weyl and gravitational anomalies appear directly as obstructions to Noether charge conservation.

\noindent(iii) We establish equivalence with CPS and stress-tensor charges. The variation of the Noether charges matches that of the CPS charges once boundary terms are treated systematically, and the finite charges agree with those obtained from the holographic stress tensor, reproducing the known Weyl and gravitational anomalies \cite{Solodukhin:2005ah,Skenderis:2009nt}.

A companion work \cite{FGWWZ} will present a detailed discussion of this Noetherian framework in pure $\mathrm{AdS}_3$ Einstein gravity, including the analysis of boundary conditions and the algebra of charges under Poisson brackets.

\section{Topological Massive Gravity}
We first clarify the definition of TMG and the class of asymptotically $\mathrm{AdS}_3$ spacetimes we consider. We work with coordinates $\{z,x^a\}$ ($a=0,1$), where $z$ is a radial coordinate with $z\to0$ at the conformal boundary. Our asymptotic boundary conditions are specified as follows:
\begin{equation}
    \label{gFGcond}
    \begin{split}
        g_{zz} &= \frac{1}{z^2} + \mathcal{O}(z^0)\,, \qquad
        g_{za} = \mathcal{O}\left(\frac{1}{z}\right)\,,\\
        g_{ab} &= \frac{1}{z^2} g^{(0)}{}_{ab}(x) + \mathcal{O}(z^0)\,,
    \end{split}
\end{equation}
where $g^{(0)}{}_{ab}$ serves as the boundary metric. We emphasize that the above asymptotic conditions are not merely a gauge choice but part of the definition of the theory under consideration. In particular, we do not assume {\it a priori} that metric components admit polynomial expansions. Other boundary conditions, such as Comp\`ere--Song--Strominger (see \cite{Compere:2013bya,Ciambelli:2020shy}), define different boundary phase spaces and allowed asymptotic symmetries, and can change which transformations carry charges. Here we focus on the generalized Fefferman--Graham class, where both gravitational and Weyl anomalous Ward identities are manifest.

Consider a cutoff surface $\Gamma_z$ at finite $z$, and denote the conformal boundary by $\Gamma$ in the limit $z\to 0$. After holographic renormalization, the TMG action can be written as
\begin{align}
    \label{TMGaction}
    S = \int_{M} \bm{L} + \int_\Gamma \bm{l}\,,
\end{align}
where the bulk Lagrangian 3-form
\begin{align}\label{BulkLagrangian}
    \bm{L} = \frac{(R + 2) \bm{\epsilon}^M}{16 \pi G} + \frac{\bm{\Gamma} \wedge \mathrm{d} \bm{\Gamma} + \frac{2}{3} \bm{\Gamma} \wedge \bm{\Gamma} \wedge \bm{\Gamma}}{32 \pi G \mu}
\end{align}
contains the Einstein--Hilbert term with a negative cosmological constant and the gravitational Chern--Simons term. The boundary Lagrangian 2-form
\begin{align}
    \bm{l}|_\Gamma &= \lim_{z \to 0} \bigg[\frac{(2 K - 2 + \log z \tilde R- 2 z \log z \gamma^{ab} D_a g_{zb}) \bm{\epsilon}^{\Gamma_z}}{16 \pi G} \nn\\
    &+ \frac{(z \gamma_{ac} \tilde{\Gamma}^{c}{}_{bd} \gamma^{de} g_{ze} - z \log z D_a g_{zb}) \mathrm{d} x^a \wedge \mathrm{d} x^b}{32 \pi G \mu}\bigg]_{\Gamma_z}
\end{align}
is first defined on $\Gamma_z$, with $K$ the trace of the extrinsic curvature, $\gamma_{ab}$ the induced metric, $\tilde \Gamma^a{}_{bc}$ its Levi--Civita connection, $D_a$ its associated derivative, and $\tilde R$ its Ricci scalar, and the limit is then taken to reach $\Gamma$. The boundary term $\bm{l}$ is chosen so that all divergences in the off-shell action are canceled, and the variational principle is well-defined under Dirichlet boundary conditions for the boundary metric. In the familiar Fefferman--Graham (FG) gauge, the gravitational Chern--Simons contribution does not require additional boundary counterterms, and the terms involving $g_{za}$ vanish, so $\bm{l}$ reduces to the usual Gibbons--Hawking--York term.

In what follows, the presence of the factor $1/\mu$ will serve as a bookkeeping device to track terms originating from the Chern--Simons sector.

\section{Noether's Theorem}
The variational principle for the renormalized TMG action can be derived as
\begin{align}\label{variation}
    \delta \bm{L} = {} & - \frac{1}{16 \pi G} E^{\mu\nu} \delta g_{\mu\nu} \bm{\epsilon}^M + \mathrm{d} \bm{\Theta}\,, \\
    \label{variationbdy}
    (\bm{\Theta} + \delta \bm{l})|_\Gamma = {} & \Big(- \frac{1}{4 \pi} T^{ab} \delta g^{(0)}{}_{ab} \bm{\epsilon}^{(0)} + \mathrm{d} \bm{C}\Big)\Big|_\Gamma\,.
\end{align}
Here $E^{\mu\nu}=0$ are the bulk equations of motion (EOMs), $\bm{\Theta}$ is the presymplectic potential 2-form, and $\bm{C}$ is a local boundary 1-form that removes the ambiguity from shifting $\bm{\Theta}$ by a total derivative. Their explicit expressions are given in \eqref{eq:Theta} and \eqref{eq:Cottonform}. The EOMs of TMG read
\begin{equation} \label{EOM}
    E_{\mu\nu} \equiv R_{\mu\nu} - \frac{1}{2} R g_{\mu\nu} - g_{\mu\nu}
    + \frac{1}{\mu} C_{\mu\nu} = 0\,,
\end{equation}
where $C_{\mu\nu}$ is the Cotton--York tensor [see \eqref{Cotton}]. The holographic boundary stress tensor $T^{ab}$ can be derived from \eqref{variation}--\eqref{variationbdy} as
\begin{widetext}
    \begin{align}
        T_{ab} = {} & \frac{1}{4 G} \bigg[\frac{1}{2} \big(g_{zz} - \frac{1}{z^2}\big) g^{(0)}{}_{ab} - \big(g_{ab} - \frac{1}{z^2} g^{(0)}{}_{ab}\big) + g^{(0)}{}_{ab} g^{(0)cd} \big(g_{cd} - \frac{1}{z^2} g^{(0)}{}_{cd}\big) \notag \\
        &\phantom{\frac{1}{4 G}\bigg[} + \frac{1}{2} z D^{(0)}{}_a g_{zb} + \frac{1}{2} z D^{(0)}{}_b g_{za} - z g^{(0)}{}_{ab} g^{(0)cd} D^{(0)}{}_c g_{zd} - \frac{1}{2} z^2 g^{(0)}{}_{ab} g^{(0)cd} g_{zc} g_{zd}\bigg] \notag \\
        {} & + \frac{1}{8 G \mu} \bigg[\Big(\epsilon^{(0)}{}_a{}^c \big(g_{bc} - \frac{1}{z^2} g^{(0)}{}_{bc}\big) - \frac{1}{2} z \big(\epsilon^{(0)}{}_a{}^c D^{(0)}{}_c g_{zb} + \epsilon^{(0)}{}_a{}^c D^{(0)}{}_b g_{zc}\big) \notag \\
        & \phantom{+ \frac{1}{8 G \mu} \bigg[} + \frac{1}{4} \big(\epsilon^{(0)d}{}_b D^{(0)}{}_c \Gamma^{(0)c}{}_{da} - \epsilon^{(0)d}{}_b g^{(0)}{}_{ae} D^{(0)c} \Gamma^{(0)e}{}_{dc} + \epsilon^{(0)dc} g^{(0)}{}_{ae} D^{(0)}{}_c \Gamma^{(0)e}{}_{bd}\big) \Big)+ (a \leftrightarrow b)\bigg]\,,
        \label{stress-tensor}
    \end{align}
\end{widetext}
where $D^{(0)}$, $\Gamma^{(0)a}{}_{bc}$, and $\epsilon^{(0)}{}_{ab}$ are associated with the boundary metric $g^{(0)}{}_{ab}$.

We denote by $\delta$ the exterior derivative on configuration space and define the corresponding vector field $X_\xi$ by $X_\xi\mathbin{\cdot}\delta g_{\mu\nu}=\mathcal{L}_\xi g_{\mu\nu}$. Then, $X_\xi\cdot$ denotes the contraction on the configuration space, while $\xi\cdot$ denotes contraction with a spacetime differential form. The diffeomorphism generator $\xi^\mu$ has the following asymptotic expansion:
\begin{equation}
    \xi^z = z \xi^{(1)z} + \mathcal{O}(z^3), \quad \xi^a = \xi^{(0)a} + \mathcal{O}(z^2)\,.
\end{equation}
Diffeomorphisms of this form preserve the general fall-off \eqref{gFGcond} while allowing the boundary metric $g^{(0)}{}_{ab}$ to transform. In particular, $\xi^{(0)a}$ acts as a diffeomorphism on the boundary, while $\xi^{(1)z}$ induces a Weyl rescaling of $g^{(0)}{}_{ab}$. Under a diffeomorphism generated by $\xi^\mu$, the variation of the renormalized TMG action can be expressed as
\begin{align}
    \label{XvarL}
    X_\xi \cdot\delta \bm{L} = {} & \mathrm{d} (\xi \cdot \bm{L} + \bm{\Xi}_\xi)\,, \\
    \label{Xvarl}
    (\xi \cdot \bm{L} + \bm{\Xi}_\xi + X_\xi \cdot\delta \bm{l})|_\Gamma = {} & (\mathrm{d} \bm{\mu}_\xi + \bm{\nu}_\xi)|_\Gamma\,,
\end{align}
where $\bm{\Xi}_\xi$ is the noncovariant boundary 2-form appearing in the variation of the Chern--Simons term under diffeomorphisms \cite{Tachikawa:2006sz}. This variation produces on $\Gamma$ a boundary 1-form $\bm{\mu}_\xi$ that will contribute to the Noether charge, and a boundary 2-form $\bm{\nu}_\xi$ [see \eqref{eq:Xixi}--\eqref{eq:muxi} for their explicit expressions]. An important feature of our construction is that $\bm{\nu}_\xi$ is independent of the bulk configuration; it depends only on the boundary metric and the parameters of the asymptotic symmetry. Explicitly,
\begin{align}\label{nu}
    &  \bm{\nu}_\xi|_\Gamma = \frac{1}{32 \pi G}\bigg[\frac{1}{\mu} \epsilon^{(0)cd} \partial_b \partial_c \Gamma^{(0)b}{}_{da} \xi^{(0)a} \nn\\
    &  + \Big(- 2 R^{(0)} + \frac{1}{\mu} \epsilon^{(0)}{}_a{}^b D^{(0)c} \Gamma^{(0)a}{}_{bc}\Big) \xi^{(1)z}\bigg] \cdot \bm{\epsilon}^{(0)}\bigg|_\Gamma\,.
\end{align}
We can see that the above expression involves only $g^{(0)}{}_{ab}$, and not subleading coefficients of the bulk metric. Hence, in the present holographic Noether analysis, we obtain a configuration-independent boundary 2-form determined solely by the boundary metric and asymptotic symmetry data, which is not manifest in the conventional CPS construction. As we show below, this term obstructs the conservation of the Noether charge and reproduces the holographic anomalies extracted from the boundary stress tensor. Therefore, asymptotic symmetries preserve the TMG action \eqref{TMGaction} up to a configuration-independent anomaly term, so that they are symmetries of the renormalized action in the Noether sense.

Now we state the relevant conclusions of Noether's theorem (see Appendix~\ref{app:NoethersTheorem} for full derivations). The associated Noether charge for an asymptotic symmetry generated by $\xi^\mu$ can be written as
\begin{align}\label{eq:NoetherCharge}
\left.H^{\text{Noether}}_\xi\right|&_\Sigma = \int_\Sigma X_\xi \cdot (\bm{\Theta} - \mathrm{d} \bm{C}) - (\xi \cdot \bm{L} + \bm{\Xi}_\xi - \mathrm{d} \bm{\mu}_\xi) \notag \\
    ={} & \int_\Sigma\frac{E^{\mu\nu} \xi_\nu \bm{\epsilon}_\mu}{16 \pi G} - \int_{\partial\Sigma} \frac{T^{ab} \xi^{(0)}{}_b \epsilon^{(0)}{}_{aa_1} \mathrm{d} x^{a_1}}{2 \pi},
\end{align}
where $\Sigma$ is a Cauchy surface and $\bm{\epsilon}_\mu := \epsilon_{\mu\mu_1\mu_2} \mathrm{d}x^{\mu_1} \wedge \mathrm{d}x^{\mu_2}$. The first term is proportional to the EOMs and vanishes on shell, while the second reproduces the boundary stress-tensor charge. From the above expression we see that only the leading component $\xi^{(0)a}$ contributes to the physical charge. Diffeomorphisms with $\xi^{(0)a}=0$ are therefore unphysical, i.e., they are gauge transformations rather than physical asymptotic symmetries. Notably, no independent Weyl charge proportional to $\xi^{(1)z}$ appears, in contrast with certain earlier analyses where such a charge was found \cite{Troessaert:2013fma,Alessio:2020ioh,Geiller:2021vpg}. This difference, however, is not a contradiction but reflects the well-known dependence of the Weyl charge on boundary conditions and on the choice of corner terms in the presymplectic structure \cite{Ciambelli:2024vhy}. In our setup, the corner term $\bm{C}$ removes the Weyl charge by fixing the ambiguity in $\bm{\Theta}$, making the Weyl symmetry pure gauge in this framework. Thus, our result is consistent with the understanding that the physicality of the Weyl symmetry is not universal but dictated by the chosen boundary treatment.

Once the physical symmetries are identified, the unphysical ones (those with $\xi^{(0)a}=0$) can be used to bring the bulk metric into convenient gauges. In particular, they allow us to impose the Weyl--Fefferman--Graham (WFG) gauge \cite{Ciambelli:2019bzz,Jia:2021hgy,Jia:2023gmk,Ciambelli:2023ott,Arenas-Henriquez:2024ypo}, where $g_{zz}=1/z^2$ exactly and $g_{za}, g_{ab}$ admit polynomial expansions in $z$, or the FG gauge where one further fixes $g_{za}=0$ \cite{Fefferman:2007rka,Fefferman:1984asd}.

With the Noether charge \eqref{eq:NoetherCharge} constructed, we now apply Noether's theorem to diffeomorphisms that strictly preserve the boundary condition \eqref{gFGcond}, i.e., those that leave $g^{(0)}{}_{ab}$ invariant. This requires $\xi^{(0)a}$ to be a conformal Killing vector on the boundary, satisfying
    \begin{align}
        \xi^{(1)z} &= \frac{1}{2} D^{(0)}{}_a \xi^{(0)a}\,,\\
        D^{(0)}{}_a \xi^{(0)}{}_b + D^{(0)}{}_b \xi^{(0)}{}_a &= g^{(0)}{}_{ab} D^{(0)}{}_c \xi^{(0)c}\,.
    \end{align}
For such asymptotic symmetries, Noether's theorem yields the following main consequences:

1. {\it Conservation up to an anomaly term.}

Let $\Gamma_{if}$ be the portion of the conformal boundary $\Gamma$ between two Cauchy slices $\Sigma_i$ and $\Sigma_f$. Evaluating \eqref{eq:NoetherCharge} on these slices, we obtain on the boundary that [see \eqref{eq:HSigmaDiffDerivation}]
\begin{equation}\label{eq:HSigmaDiff}
H^{\text{Noether}}_{ \xi}|_{\Sigma_f - \Sigma_i} \approx \int_{\Gamma_{if}} \bm{\nu}_\xi\,,
\end{equation}

where $\bm{\nu}_\xi$ is given in \eqref{nu} and does not depend on the bulk configuration. For simplicity, we will denote $\Gamma_{if}$ as $\Gamma$ when no confusion can arise. The Noether charge is thus conserved on shell up to a universal, configuration-independent contribution $\bm{\nu}_\xi$, fixed solely by the boundary metric and the asymptotic symmetry parameters. This term is naturally identified as an anomaly and is obtained directly from the Noether construction, without requiring the explicit boundary stress tensor.

2. {\it Asymptotic symmetries preserve the EOMs.}

Since $X_\xi$ is constructed to preserve our boundary conditions and is generated by a diffeomorphism of the bulk metric, it follows directly that [see \eqref{eq:EOMTransformationDerivation}]
\begin{equation}\label{eq:EOMTransformation}
    X_\xi \cdot \delta E_{\mu\nu} \approx 0\,.
\end{equation}
In other words, the asymptotic symmetries map solutions to solutions (up to terms that vanish on shell). While this is a natural consistency requirement for any asymptotic symmetry, its validity is generally not automatic.\footnote{For instance, the conformal symmetry in classical Liouville theory preserves the equation of motion, which is a nontrivial consequence of Noether's theorem \cite{FGWWZ}. }

3. {\it Equivalence of the Noether and CPS charges.}

In the standard CPS formalism \cite{Tachikawa:2006sz,Cheng:2015nwe,Jiang:2019qvd}, conserved charges are defined via the presymplectic form derived from the bulk Lagrangian. In the presence of noncovariant terms such as the gravitational Chern--Simons term, this construction comes with boundary ambiguities. As detailed in Appendix~\ref{app:cps}, we construct the CPS charge $\bm{Q}'_\xi$ by carefully treating the noncovariant variations associated with the Chern--Simons term and show that its variation matches that of our Noether charge [see \eqref{eq:NoetherCharge&CPSChargeDerivation}]
\begin{equation}\label{eq:NoetherCharge&CPSCharge}
    \int_{\partial\Sigma} \delta \bm{Q}'_\xi \approx \delta H^{\text{Noether}}_{\xi}\,.
\end{equation}
This establishes the agreement between the two frameworks at the level of charge variations. It also shows that the Noether construction is compatible with CPS treatments in which boundary terms are incorporated into the symplectic data. The Noether construction, however, directly provides a finite charge $H^{\text{Noether}}_{\xi}$ that includes the configuration-independent anomaly term, whereas in the CPS approach one typically only obtains $\delta Q$ and must fix constant terms by additional input.

\section{\texorpdfstring{\rule{0pt}{6.25ex}}{}Gravitational and Weyl Anomalies}
The divergence and trace of the renormalized boundary stress tensor can be obtained from the expression \eqref{stress-tensor}:
\begin{align}
    \label{divT}
    D^{(0)b} T_{ab} = {} & \lim_{z \to 0} \frac{E_{za}}{4 G z} + \frac{\epsilon^{(0)cd} \partial_b \partial_c \Gamma^{(0)b}{}_{da}}{16 G \mu}\,, \\
    \label{traceT}
    g^{(0)ab} T_{ab} = {} & \lim_{z \to 0} \frac{E_{zz}}{4 G} - \frac{R^{(0)}}{8 G} + \frac{\epsilon^{(0)}{}_a{}^b D^{(0)c} \Gamma^{(0)a}{}_{bc}}{16 G \mu}\,,
\end{align}
where the identity \eqref{eq:DivStressTensorCI} is used. Under the on-shell condition, these give the anomalous gravitational and Weyl-Ward identities of the dual CFT, which reproduce the known holographic gravitational and Weyl anomalies \cite{Solodukhin:2005ah,Skenderis:2009nt}.

As already indicated by \eqref{eq:HSigmaDiff}, the same anomalies can be obtained directly from Noether's theorem, without explicit reference to $T_{ab}$. We now demonstrate this equivalence explicitly. Starting from the renormalized variational principle \eqref{variation}, the on-shell variation of the action under a diffeomorphism is
\begin{widetext}
\begin{align}
\label{XdeltaS1}
    X_\xi \cdot \delta S &\approx - \frac{1}{4 \pi}\int_\Gamma T^{ab} \left(X_\xi \cdot \delta g^{(0)}{}_{ab}\right) \bm{\epsilon}^{(0)} + \int_{\Sigma_f - \Sigma_i} X_\xi \cdot (\bm{\Theta} - \mathrm{d} \bm{C}) \nn \\
    & = \frac{1}{2 \pi} \int_\Gamma \left(D^{(0)b} T_{ab} \xi^{(0)a} + g^{(0)ab} T_{ab} \xi^{(1)z}\right) \bm{\epsilon}^{(0)} + \frac{1}{2 \pi} \int_{\Sigma_f - \Sigma_i}\left[\mathrm{d} \left(T^{ab} \xi^{(0)}{}_b \epsilon^{(0)}{}_{aa_1} \mathrm{d} x^{a_1}\right)+ X_\xi \cdot (\bm{\Theta} - \mathrm{d} \bm{C})\right]\,.
\end{align}
\end{widetext}
On the other hand, it follows from \eqref{XvarL} and \eqref{Xvarl} that
\begin{equation}
\label{XdeltaS2}
    X_\xi \cdot \delta S = \int_\Gamma \bm{\nu}_\xi + \int_{\Sigma_f - \Sigma_i} (\xi \cdot \bm{L} + \bm{\Xi}_\xi - \mathrm{d} \bm{\mu}_\xi)\,.
\end{equation}
Comparing the above two expressions, we find on the conformal boundary $\Gamma$ that
\begin{equation}
\int_\Gamma \bm{\nu}_\xi = \frac{1}{2 \pi} \int_\Gamma \Big(D^{(0)b} T_{ab} \xi^{(0)a} + g^{(0)ab} T_{ab} \xi^{(1)z}\Big) \bm{\epsilon}^{(0)}\,.
\end{equation}
This identity provides the key structural link between the Noether and holographic descriptions. The left-hand side is the same boundary term that appears in \eqref{eq:HSigmaDiff} as the obstruction to Noether charge conservation, while the right-hand side is the anomalous Ward identity written in stress-tensor form. Hence, the gravitational and Weyl anomalies can be read off directly from the configuration-independent 2‑form $\bm{\nu}_\xi$, without invoking the full stress tensor. Since $\bm{\nu}_\xi$ depends only on the boundary metric and asymptotic symmetry parameters, this anomaly term is independent of the bulk solution and is fixed for all configurations with the same boundary data. Moreover, equating the terms in \eqref{XdeltaS1} and \eqref{XdeltaS2} on a Cauchy slice demonstrates the consistency between the Noether charge \eqref{eq:NoetherCharge} evaluated on shell and the charge induced by the boundary stress tensor.

The anomalies in \eqref{divT} and \eqref{traceT} are the \emph{consistent} gravitational and Weyl anomalies of the boundary theory, which are not covariant. A \emph{covariant} form of anomalies is obtained by adding the Bardeen--Zumino polynomial to the stress tensor, i.e., by shifting the stress tensor by a local functional of the connection \cite{Bardeen:1984pm}. Specifically, the Bardeen--Zumino improvement removes the second (noncovariant) term in the Weyl anomaly, leaving only the standard Ricci scalar term in the covariant scheme \cite{Skenderis:2009nt}. Within the consistent scheme, one may instead add a local counterterm on the boundary of the form
\begin{equation}
g^{(0)}{}_{ac} \Gamma^{(0)c}{}_{bd}\, g^{(0)de} \Gamma^{(0)f}{}_{ef}\,
\mathrm{d} x^a \wedge \mathrm{d} x^b\,.
\end{equation}
This transfers the noncovariant piece of the Weyl anomaly into the gravitational anomaly. In this way, the gravitational Chern--Simons term contributes only to the diffeomorphism anomaly, while the Weyl anomaly is sourced solely by the Einstein--Hilbert term. This is a manifestation of a mixed Weyl-diffeomorphism anomaly: one can redistribute it between the trace and divergence of $T_{ab}$ using local counterterms, but cannot remove both simultaneously \cite{Bonora:1985cq}.

Finally, the appearance of the boundary anomaly from the bulk effective action is a realization of the anomaly inflow mechanism \cite{Callan:1984sa}. For the gravitational anomaly, it is well-known that the bulk gravitational Chern--Simons term on a manifold with boundary gives rise to the thermal Hall effect familiar from topological phases \cite{Read:1999fn,Wang:2010xh,Ryu:2010ah,Stone:2012ud}. Although the boundary in our discussion is asymptotic rather than a physical edge, it reflects the same bulk-boundary correspondence.\footnote{However, note the conceptual distinction that holography is a duality rather than a literal coupling of two independent systems.} This picture extends naturally to the Weyl anomaly when a Weyl connection is present \cite{Jia:2021hgy}. Using the unphysical symmetries, our boundary condition \eqref{gFGcond} can be fixed to the WFG gauge, in which a natural Weyl connection is induced on the boundary \cite{Ciambelli:2019bzz,Jia:2021hgy,Jia:2023gmk}. With this induced connection, the Weyl anomaly appears as the obstruction to gauging the Weyl symmetry, and its form is matched by the boundary term that arises from the transformation of the bulk action. Thus, both the gravitational and Weyl anomalies admit a unified inflow interpretation in the present framework.

\section{Conclusions}
Through a Noetherian treatment, we have provided a formulation of holographic anomalies in $\mathrm{AdS}_3/\mathrm{CFT}_2$, in which boundary effects are incorporated via off-shell holographic renormalization, and asymptotic symmetries, their charges, and the associated gravitational and Weyl anomalies are treated within a unified framework.

The main lesson is that holographic anomalies appear as configuration-independent Noether obstructions to asymptotic charge conservation. In TMG this obstruction is the boundary 2-form $\bm{\nu}_\xi$, which controls the nonconservation of the Noether charge and reproduces the gravitational and Weyl anomalous Ward identities directly, without constructing the full boundary stress tensor. The variation of the resulting Noether charges agrees with the CPS charge variation, while the finite charges agree with the holographic stress-tensor charges.

Although we have focused on TMG, the construction relies on general ingredients: a renormalized action with boundary terms, asymptotic transformations preserving the boundary conditions, and a possible anomalous boundary variation. These ingredients also arise in holographic theories with gravitational, gauge, or mixed Chern--Simons terms. It would therefore be interesting to apply the same Noetherian mechanism to mixed gauge-gravitational anomalies and higher-dimensional holographic anomalies.

\begin{acknowledgments}
    We thank Kang Liu and Zi-en Gao for collaboration in the early stages of this project. We also thank Luca Ciambelli, Minghao Gao, Zheng-Cheng Gu, Zi-Qian Hu, Xiang Li, Junkai Wang, Xiao-Shuai Wang, Qiang Wen, Yunke Zhao for helpful discussions. All calculations in this work were performed by the authors using Mathematica, including the \href{http://www.xact.es}{xAct} package developed by Jos\'e M.~Mart\'in-Garc\'ia et al. Large language models were used solely for language editing under the authors' instruction and review. This work is supported by the National Natural Science Foundation of China (Grant No.12575079, 12447101).
\end{acknowledgments}

\clearpage
\onecolumngrid

\appendix

\section{Curvature Tensors and Asymptotic Field Equations}\label{app:curv}

\subsection{Metric Notation and Asymptotic Expansions}

We first introduce the metric notation and asymptotic expansions used throughout the appendices. To facilitate the analysis of subleading terms in the asymptotic expansion, we define the deviations from the leading-order $\mathrm{AdS}_3$ background as
\begin{equation}
    \Delta g_{zz} = g_{zz} - \frac{1}{z^2} \,, \qquad \Delta g_{ab} = g_{ab} - \frac{1}{z^2} g^{(0)}{}_{ab} \,, \qquad \Delta g = g^{(0)ab} \Delta g_{ab} \,.
\end{equation}

Consistent with the asymptotic boundary conditions \eqref{gFGcond}, the metric components admit the following asymptotic expansions in the limit $z \to 0$
\begin{align}
    & \exists\, r > 0\,, \quad \text{s.t.} \quad g_{zz} = \frac{1}{z^2} + g^{(2)}{}_{zz}(x^a) + o(z^r) \,, \qquad \Delta g_{zz} = g^{(2)}{}_{zz}(x^a) + o(z^r)\,; \\
    & \exists\, s > 0\,, \quad \text{s.t.} \quad g_{za} = \frac{1}{z} g^{(-1)}{}_{za}(x^a) + o(z^{- 1 + s})\,; \\
    & \exists\, t > 0\,, \quad \text{s.t.} \quad g_{ab} = \frac{1}{z^2} g^{(0)}{}_{ab}(x^a) + g^{(2)}{}_{ab}(x^a) + o(z^t) \,, \qquad \Delta g_{ab} = g^{(2)}{}_{ab}(x^a) + o(z^t)\,.
\end{align}
where the coefficients $g^{(k)}{}_{\mu\nu}$ depend only on the boundary coordinates $x^a$. With this more detailed expansion, the derivative with respect to $z$ can be further simplified. These expansions will be used throughout the appendices to evaluate the boundary behavior of various tensors.

\subsection{Curvature Tensors}

We summarize the conventions for curvature tensors used throughout the text, followed by the analysis of the EOMs under the asymptotic boundary conditions \eqref{gFGcond}.

The Schouten tensor and Cotton--York tensor are defined as
\begin{equation}
\label{Cotton}
    P_{\mu\nu} = R_{\mu\nu} - \frac{1}{4} R g_{\mu\nu} \,, \qquad  C_{\mu\nu} = \epsilon_{\mu\rho\sigma} \nabla^\rho P^\sigma{}_\nu = \frac{1}{2} (\epsilon_{\mu\rho\sigma} \nabla^\rho R^\sigma{}_\nu + \epsilon_{\nu\rho\sigma} \nabla^\rho R^\sigma{}_\mu)\,.
\end{equation}
The properties of the latter can be summarized as
\begin{equation}
    g^{\mu\nu} C_{\mu\nu} = 0\,, \qquad \epsilon^{\lambda\mu\nu} C_{\mu\nu} = 0\,, \qquad   \nabla^\nu C_{\mu\nu} = 0\,.
\end{equation}

Under the asymptotic boundary conditions \eqref{gFGcond}, the components of the Cotton tensor behave asymptotically as
\begin{align}
    C_{zz} = {} & \mathcal{O}(z^2) \,, \\
    C_{za} = {} & \epsilon^{(0)bc} \bigg[- \frac{1}{4} z g^{(0)}{}_{ac} D^{(0)}{}_b R^{(0)} + (\frac{1}{2} z - \frac{1}{2} z^2 \partial_z - \frac{1}{4} z^3 \partial_z^2) g^{(0)}{}_{ac} D^{(0)}{}_b \Delta g + (- z - \frac{1}{2} z^2 \partial_z) g^{(0)}{}_{ac} D^{(0)d} \Delta g_{bd} \notag \\
        & \phantom{\epsilon^{(0)bc} \bigg[} + (- \frac{3}{2} z^2 \partial_z - \frac{1}{2} z^3 \partial_z^2) D^{(0)}{}_c \Delta g_{ab} + (\frac{3}{4} z^2 + \frac{1}{2} z^3 \partial_z) g^{(0)}{}_{ac} R^{(0)} g_{zb} + \frac{1}{2} z^2 g^{(0)}{}_{ac} D^{(0)2} g_{zb} \notag \\
        & \phantom{\epsilon^{(0)bc} \bigg[} + g_{zb} (\frac{3}{2} z^3 \partial_z + \frac{3}{2} z^4 \partial_z^2 + \frac{1}{4} z^5 \partial_z^3) (g^{(0)}{}_{ac} \Delta g - 2 \Delta g_{ac}) \notag \\
        & \phantom{\epsilon^{(0)bc} \bigg[} + (\frac{1}{2} z^2 + \frac{1}{2} z^3 \partial_z) D^{(0)}{}_c (D^{(0)}{}_a g_{zb} - D^{(0)}{}_b g_{za} - g^{(0)}{}_{ab} D^{(0)d} g_{zd}) \notag \\
    & \phantom{\epsilon^{(0)bc} \bigg[} + g_{zb} (z^3 + 2 z^4 \partial_z + \frac{1}{2} z^5 \partial_z^2) (D^{(0)}{}_a g_{zc} + D^{(0)}{}_c g_{za} - g^{(0)}{}_{ac} D^{(0)d} g_{zd}) + \mathcal{O}(z^3)\bigg] \,, \\
    C_{az} = {} & \epsilon^{(0)}{}_a{}^c \bigg[\frac{1}{4} z D^{(0)}{}_c R^{(0)} + (- \frac{1}{2} z - z^2 \partial_z - \frac{1}{4} z^3 \partial_z^2) D^{(0)b} (g^{(0)}{}_{bc} \Delta g - 2 \Delta g_{bc}) \notag \\
        & \phantom{\epsilon^{(0)}{}_a{}^c \bigg[} + (- \frac{1}{2} z^2 - \frac{1}{4} z^3 \partial_z) g_{zc} R^{(0)} + (- z^2 - \frac{1}{2} z^3 \partial_z) D^{(0)2} g_{zc} \notag \\
        & \phantom{\epsilon^{(0)}{}_a{}^c \bigg[} + g^{(0)bd} g_{zb} (\frac{3}{2} z^2 \partial_z + \frac{3}{2} z^4 \partial_z^2 + \frac{1}{4} z^5 \partial_z^3) (g^{(0)}{}_{cd} \Delta g - 2 \Delta g_{cd}) \notag \\
    & \phantom{\epsilon^{(0)}{}_a{}^c \bigg[} + g^{(0)bd} g_{zb} (z^3 + 2 z^4 \partial_z + \frac{1}{2} z^5 \partial_z^2) (D^{(0)}{}_c g_{zd} + D^{(0)}{}_d g_{zc} - g^{(0)}{}_{cd} D^{(0)e} g_{ze}) + \mathcal{O}(z^3)\bigg] \,, \\
    C_{ab} = {} & \epsilon^{(0)}{}_a{}^c \bigg[(\frac{3}{2} z \partial_z + \frac{3}{2} z^2 \partial_z^2 + \frac{1}{4} z^3 \partial_z^3) (g^{(0)}{}_{bc} \Delta g - 2 \Delta g_{bc}) \notag \\
    & \phantom{\epsilon^{(0)}{}_a{}^c \bigg[} + (z + 2 z^2 \partial_z + \frac{1}{2} z^3 \partial_z^2) (D^{(0)}{}_b g_{zc} + D^{(0)}{}_c g_{zb} - g^{(0)}{}_{bc} D^{(0)d} g_{zd}) + \mathcal{O}(z^2)\bigg]\,.
\end{align}
$C_{za} = C_{az}$ holds explicitly at least in the boundary limit $z \to 0$. These fall-off conditions are crucial for establishing the finiteness of the action and the validity of the variational principle.

\subsection{Asymptotic Field Equations}

With the curvature tensors defined, the EOMs for TMG are given by \eqref{EOM}. Taking the trace of this equation implies $R = -6$, which further simplifies the EOMs to $R_{\mu\nu} + 2 g_{\mu\nu} + \frac{1}{\mu} C_{\mu\nu} = 0$. The constant scalar curvature condition $R = -6$ imposes a constraint on the trace of the subleading metric perturbation $\Delta g \equiv g^{(0)ab} \Delta g_{ab}$. Explicitly,
\begin{equation}
    R^{(0)} = (- 2 + 2 z \partial_z) \Delta g_{zz} + (- 2 + 2 z \partial_z + z^2 \partial_z^2) \Delta g - 2 z^2 \partial_z D^{(0)a} g_{za} + (- 2 z^2 - 2 z^3 \partial_z) (g^{(0)ab} g_{za} g_{zb}) + \mathcal{O}(z^4) \,.
\end{equation}
In the limit $z \to 0$, this yields the relation:
\begin{equation}
    \lim_{z \to 0} \Delta g = \lim_{z \to 0} \left[- \frac{1}{2} R^{(0)} - \Delta g_{zz} - z^2 \partial_z D^{(0)a} g_{za} + (- z^2 - z^3 \partial_z) (g^{(0)ab} g_{za} g_{zb})\right] \,.
\end{equation}
Finally, substituting these expansions into the field equations, we find the asymptotic behavior of the components of the EOMs
\begin{align}
    \lim_{z \to 0} (R_{zz} + 2 g_{zz} + \frac{1}{\mu} C_{zz}) = {} & 0 \,, \\
    \lim_{z \to 0} (R_{za} + 2 g_{za} + \frac{1}{\mu} C_{za}) = {} & \lim_{z \to 0} \bigg[z (\delta_a{}^b + \frac{1}{\mu} \epsilon_a{}^b) (\frac{1}{2} z D^{(0)}{}_b R^{(0)} + \frac{1}{2} z D^{(0)}{}_b \Delta g_{zz} + z D^{(0)c} \Delta g_{bc} \notag \\
    & \phantom{\lim_{z \to 0} \bigg[} - \frac{1}{4} z^2 g_{zb} R^{(0)} - \frac{1}{2} z^2 D^{(0)2} g_{zb} - \frac{1}{2} z^2 D^{(0)}{}_b D^{(0)c} g_{zc} - z^3 g^{(0)cd} g_{zc} D^{(0)}{}_b g_{zd})\bigg] \,, \\
    \lim_{z \to 0} (R_{ab} + 2 g_{ab} + \frac{1}{\mu} C_{ab}) = {} & \lim_{z \to 0} \left[\frac{1}{2} R^{(0)} g^{(0)}{}_{ab} + \Delta g_{zz} g^{(0)}{}_{ab} + \Delta g g^{(0)}{}_{ab} - z g^{(0)}{}_{ab} D^{(0)c} g_{zc} + z^3 g^{(0)}{}_{ab} g^{(0)cd} g_{zc} \partial_z g_{zd}\right] \,.
\end{align}
These asymptotic relations are crucial for verifying the finiteness of the action and deriving the boundary stress tensor.

\section{Explicit Forms of Variational Terms}\label{app:var}

In this section, we provide the detailed expressions for the presymplectic potential and boundary terms introduced in the variational principle \eqref{variation} and \eqref{variationbdy} as well as the diffeomorphism analysis \eqref{XvarL} and \eqref{Xvarl}.

The presymplectic potential $\theta = \int_\Sigma \bm{\Theta} - \int_{\partial\Sigma} \bm{C}$ includes the bulk presymplectic potential 2-form $\bm{\Theta}$ derived from the bulk Lagrangian \eqref{BulkLagrangian}, which is given by
\begin{equation}
\label{eq:Theta}
    \bm{\Theta} = \frac{1}{32 \pi G} (g^{\rho\mu} \nabla^\nu \delta g_{\mu\nu} - \nabla^\rho (g^{\mu\nu} \delta g_{\mu\nu})) \epsilon^M{}_{\rho\mu_1\mu_2} \mathrm{d} x^{\mu_1} \wedge \mathrm{d} x^{\mu_2} + \frac{1}{32 \pi G \mu} (2 g^{\rho\sigma} R_{\mu\rho} \delta g_{\nu\sigma} - \Gamma^\rho{}_{\mu\sigma} \delta \Gamma^\sigma{}_{\nu\rho}) \mathrm{d} x^{\mu} \wedge \mathrm{d} x^{\nu} \, ,
\end{equation} and the boundary presymplectic potential 1-form $\bm{C}$, which ensures the well-posedness of the variational principle \eqref{variationbdy} under Dirichlet boundary conditions, takes the asymptotic form \begin{align}
    \bm{C}|_\Gamma = {} & \lim_{z \to 0} \frac{1}{16 \pi G} \Big[- \gamma^{\mu\nu} n^\rho \delta g_{\nu\rho} \epsilon^{\Gamma_z}{}_{\mu\mu_1} \mathrm{d} x^{\mu_1} + \log z \left(\gamma^{ab} \gamma^{cd} - \gamma^{bc} \gamma^{ad}\right) D_d \delta \gamma_{bc} \epsilon^{\Gamma_z}{}_{aa_1} \mathrm{d} x^{a_1} \notag \\
    & \phantom{\lim_{z \to 0} \frac{1}{16 \pi G} \Big[} + z \log z \left(- 2 \gamma^{ab} \delta g_{zb} + 2 \gamma^{ab} \gamma^{cd} \delta \gamma_{bc} g_{zd} - \gamma^{ab} \gamma^{cd} g_{zb} \delta \gamma_{cd}\right) \epsilon^{\Gamma_z}{}_{aa_1} \mathrm{d} x^{a_1}\Big] \notag \\
    & + \frac{1}{32 \pi G \mu} \left(- 2 z g^{(0)bc} g_{zc} \delta g^{(0)}{}_{ab} + z \delta g_{za} - z \log z \delta g_{za}\right) \mathrm{d} x^a \notag \\
    & + \frac{1}{32 \pi G \mu} \frac{1}{4} \left(\epsilon^{(0)}{}_d{}^b \Gamma^{(0)cda} - \epsilon^{(0)}{}_d{}^b \Gamma^{(0)adc} + \epsilon^{(0)}{}_d{}^c \Gamma^{(0)abd} + (a \leftrightarrow b)\right) \delta g_{ab} \epsilon^{(0)}{}_{ca_1} \mathrm{d} x^{a_1} \notag \\
    = {} & \frac{1}{16 \pi G} \bigg[z g^{(0)ab} \delta g_{zb} - z g^{(0)ab} g^{(0)cd} g_{zd} \delta g^{(0)}{}_{bc} + \log z \left(g^{(0)ab} g^{(0)cd} - g^{(0)bc} g^{(0)ad}\right) D^{(0)}{}_d \delta g^{(0)}{}_{bc} \notag \\
    & \phantom{\frac{1}{16 \pi G} \bigg[} + z \log z \left(- 2 g^{(0)ab} \delta g_{zb} + 2 g^{(0)ab} g^{(0)cd} g_{zd} \delta g^{(0)}{}_{bc} - g^{(0)ab} g^{(0)cd} g_{zb} \delta g^{(0)}{}_{cd}\right)\bigg] \epsilon^{(0)}{}_{aa_1} \mathrm{d} x^{a_1} \notag \\
    & + \frac{1}{32 \pi G \mu} \left(- 2 z g^{(0)bc} g_{zc} \delta g^{(0)}{}_{ab} + z \delta g_{za} - z \log z \delta g_{za}\right) \mathrm{d} x^a \notag \\
    & + \frac{1}{32 \pi G \mu} \frac{1}{4} \left(\epsilon^{(0)}{}_d{}^b \Gamma^{(0)cda} - \epsilon^{(0)}{}_d{}^b \Gamma^{(0)adc} + \epsilon^{(0)}{}_d{}^c \Gamma^{(0)abd} + (a \leftrightarrow b)\right) \delta g_{ab} \epsilon^{(0)}{}_{ca_1} \mathrm{d} x^{a_1}\,.
    \label{eq:Cottonform}
\end{align}

Turning to the variation induced by asymptotic diffeomorphisms, the boundary terms defined in \eqref{XvarL} and \eqref{Xvarl} are
\begin{align}
\label{eq:Xixi}
    \bm{\Xi}_\xi = {} & \frac{1}{32 \pi G \mu} \partial_\rho \xi^\sigma \partial_\mu \Gamma^\rho{}_{\nu\sigma} \mathrm{d} x^\mu \wedge \mathrm{d} x^\nu \,, \\
    \bm{\mu}_\xi|_\Gamma = {} & \lim_{z \to 0} \bigg[\frac{1}{8 \pi G} \big((K - 1) \gamma^\mu{}_\nu \xi^\nu - \gamma^{\mu\nu} D_\nu (n_\rho \xi^\rho)\big) \epsilon^{\Gamma_z}{}_{\mu\mu_1} \mathrm{d} x^{\mu_1} + \frac{1}{16 \pi G} \log z (\gamma^{ac} \gamma^{bd} - \gamma^{ab} \gamma^{cd}) D_b (X_\xi \cdot \delta \gamma_{cd}) \epsilon^{\Gamma_z}{}_{aa_1} \mathrm{d} x^{a_1} \notag \\
        & \phantom{\lim_{z \to 0} \bigg[} + \frac{1}{16 \pi G} z \log z \big(-2 \gamma^{ab} (X_\xi \cdot \delta g_{zb}) + 2 \gamma^{ab} \gamma^{cd} (X_\xi \cdot \delta \gamma_{bc}) g_{zd} - \gamma^{ab} \gamma^{cd} g_{zb} (X_\xi \cdot \delta \gamma_{cd})\big) \epsilon^{\Gamma_z}{}_{aa_1} \mathrm{d} x^{a_1}\bigg] \notag \\
    & + \frac{1}{32 \pi G \mu} \left(- \epsilon^{(0)cd} \partial_c \Gamma^{(0)b}{}_{da} \xi^{(0)a} \epsilon^{(0)}{}_{ba_1} - \epsilon^{(0)}{}_a{}^b \Gamma^{(0)a}{}_{bc} \xi^{(1)z} \epsilon^{(0)c}{}_{a_1}\right) \mathrm{d} x^{a_1} \notag \\
    & + \frac{1}{32 \pi G \mu} \left[z g^{(0)cd} \Gamma^{(0)b}{}_{ca} \xi^{(0)}{}_b g_{zd} + 2 z g_{za} \xi^{(1)z} - z g_{zb} D^{(0)b} \xi^{(0)}{}_a - z \log z (X_\xi \cdot \delta g_{za})\right] \mathrm{d} x^a \notag \\
    = {} & \frac{1}{16 \pi G} \bigg[\frac{2}{z^2} \xi^{(0)a} - 2 \Delta g_{zz} \xi^{(0)a} - g^{(0)bc} \Delta g_{bc} \xi^{(0)a} - z g^{(0)bc} \partial_z \Delta g_{bc} \xi^{(0)a} + 2 z g^{(0)bc} D^{(0)}{}_b g_{zc} \xi^{(0)a} \notag \\
    & \phantom{\frac{1}{16 \pi G} \bigg[} + 2 z^2 g^{(0)bc} g_{zb} g_{zc} \xi^{(0)a} + \frac{2}{z^2} (\xi^a - \xi^{(0)a}) + 2 g^{(0)ab} D^{(0)}{}_b \xi^{(1)z} + 2 z g^{(0)ab} g_{zb} \xi^{(1)z} \notag \\
    & \phantom{\frac{1}{16 \pi G} \bigg[} + \log z \Big(D^{(0)}{}_b \big[(g^{(0)bc} D^{(0)}{}_c \xi^{(0)a} - g^{(0)ac} D^{(0)}{}_c \xi^{(0)b}) + 2 z (g^{(0)bc} g_{zc} \xi^{(0)a} - g^{(0)ac} g_{zc} \xi^{(0)b})\big] \notag \\
    & \phantom{\frac{1}{16 \pi G} \bigg[} + R^{(0)} \xi^{(0)a} - 2 z g^{(0)bc} D^{(0)}{}_b g_{zc} \xi^{(0)a} - \frac{2}{z^2} \partial_z (\xi^a - \xi^{(0)a}) - 2 z g^{(0)ab} \partial_z (z g_{zb}) \xi^{(1)z}\Big)\bigg] \epsilon^{(0)}{}_{aa_1} \mathrm{d} x^{a_1} \notag \\
    & + \frac{1}{32 \pi G \mu} \left(- \epsilon^{(0)cd} \partial_c \Gamma^{(0)b}{}_{da} \xi^{(0)a} \epsilon^{(0)}{}_{ba_1} - \epsilon^{(0)}{}_a{}^b \Gamma^{(0)a}{}_{bc} \xi^{(1)z} \epsilon^{(0)c}{}_{a_1}\right) \mathrm{d} x^{a_1} \notag \\
    & + \frac{1}{32 \pi G \mu} \left[z g^{(0)cd} \Gamma^{(0)b}{}_{ca} \xi^{(0)}{}_b g_{zd} + 2 z g_{za} \xi^{(1)z} - z g_{zb} D^{(0)b} \xi^{(0)}{}_a - z \log z (X_\xi \cdot \delta g_{za})\right] \mathrm{d} x^a \,, \\
    \bm{\nu}_\xi|_\Gamma = {} & \lim_{z \to 0} \frac{1}{16 \pi G} (\tilde{R} - K_{\mu\nu} K^{\mu\nu} + K^2 - 2 K + 2) n_\rho \xi^\rho \bm{\epsilon}^{\Gamma_z} + \frac{1}{32 \pi G \mu} \left(\epsilon^{(0)cd} \partial_b \partial_c \Gamma^{(0)b}{}_{da} \xi^{(0)a} + \epsilon^{(0)}{}_a{}^b D^{(0)c} \Gamma^{(0)a}{}_{bc} \xi^{(1)z}\right) \bm{\epsilon}^{(0)} \notag \\
    = {} & \frac{1}{32 \pi G} \left[\frac{1}{\mu} \epsilon^{(0)cd} \partial_b \partial_c \Gamma^{(0)b}{}_{da} \xi^{(0)a} + \left(- 2 R^{(0)} + \frac{1}{\mu} \epsilon^{(0)}{}_a{}^b D^{(0)c} \Gamma^{(0)a}{}_{bc}\right) \xi^{(1)z}\right] \cdot \bm{\epsilon}^{(0)}\,.
    \label{eq:muxi}
\end{align}
Note that $\bm{\nu}_\xi$ captures the anomaly and is indeed configuration-independent.

\section{Identities for Configuration-Independent Terms in Stress Tensor via Variational Consistency}\label{app:id}

In the main text, we derived the configuration-independent anomaly term $\bm{\nu}_\xi$ and the associated Noether charge contribution that avoids the explicit and lengthy expression of the boundary stress tensor. In this section, we provide the detailed derivation of these results. The key trick is to compute the same variation in two different but equivalent ways---in the spirit of Noether's original work. We evaluate the variation of the configuration-independent part of the bulk presymplectic potential, denoted by $\bar{\bm{\Theta}}$, first via the direct variation of the affine connection, and then via the Lie derivative associated with an asymptotic symmetry.

We define the configuration-independent part of the bulk presymplectic potential as
\begin{equation}
    \bar{\bm{\Theta}} := - \Gamma^{(0)c}{}_{ad} \delta\Gamma^{(0)d}{}_{bc} \mathrm{d} x^a \wedge \mathrm{d} x^b \subset \bm{\Theta}\,.
\end{equation}
Using the standard variation of the affine connection $\delta \Gamma^{(0)c}{}_{ab} = \frac{1}{2} g^{(0)cd} \left(D^{(0)}{}_a \delta g^{(0)}{}_{bd} + D^{(0)}{}_b \delta g^{(0)}{}_{ad} - D^{(0)}{}_d \delta g^{(0)}{}_{ab}\right)$, the integral of $\bar{\bm{\Theta}}$ over the boundary $\Gamma$ can be expressed as (after integration by parts)
\begin{equation}
    \int_\Gamma \bar{\bm{\Theta}} = - \int_\Gamma \frac{1}{4} D^{(0)}{}_c \mathcal{T}^{abc} \delta g^{(0)}{}_{ab} \bm{\epsilon}^{(0)} + \int_{\partial\Gamma} \frac{1}{4} \mathcal{T}^{abc} \delta g^{(0)}{}_{ab} \epsilon^{(0)}{}_{c a_1} \mathrm{d} x^{a_1}\,.
\end{equation}
Here, to simplify the expression, we have introduced $\mathcal{T}^{abc} := \epsilon^{(0)}{}_d{}^b \Gamma^{(0)c}{}_{ef} g^{(0)ed} g^{(0)fa} - \epsilon^{(0)}{}_d{}^b \Gamma^{(0)a}{}_{ef} g^{(0)ed} g^{(0)fc} + \epsilon^{(0)}{}_d{}^c \Gamma^{(0)a}{}_{ef} g^{(0)eb} g^{(0)fd} + (a \leftrightarrow b)$, which by construction is symmetric as $\mathcal{T}^{abc} = \mathcal{T}^{bac}$.

Now consider the specific variation induced by an asymptotic symmetry generated by $\xi$, which acts on the background metric as $X_\xi = \int \mathrm{d}^2 x \left(D^{(0)}{}_a \xi^{(0)}{}_b + D^{(0)}{}_b \xi^{(0)}{}_a - 2 \xi^{(1)z} g^{(0)}{}_{ab}\right) \frac{\delta}{\delta g^{(0)}{}_{ab}}$ since we are currently focusing on configuration-independent terms. Substituting this into the expression above yields the first form of the variation
\begin{align}
    X_\xi \cdot \int_\Gamma \bar{\bm{\Theta}}
    = {} & \int_\Gamma \frac{1}{2} \left(\xi^{(0)}{}_a D^{(0)}{}_b D^{(0)}{}_c \mathcal{T}^{abc} + g^{(0)}{}_{ab} D^{(0)}{}_c \mathcal{T}^{abc} \xi^{(1)z}\right) \bm{\epsilon}^{(0)} \notag \\
    & + \int_{\partial\Gamma} \frac{1}{2} \left(\mathcal{T}^{abc} D^{(0)}{}_b \xi^{(0)}{}_a - \xi^{(0)}{}_a D^{(0)}{}_b \mathcal{T}^{acb} - g^{(0)}{}_{ab} \mathcal{T}^{abc} \xi^{(1)z}\right) \epsilon^{(0)}{}_{c a_1} \mathrm{d} x^{a_1}\,.
\end{align} Alternatively, we can compute the same quantity by means of the fact that the variation is induced by a diffeomorphism. Using the explicit diffeomorphism of the connection $X_{\xi^{(0)}} \cdot \delta \Gamma^{(0)c}{}_{ab} = \xi^{(0)d} \partial_d \Gamma^{(0)c}{}_{ab} - \Gamma^{(0)d}{}_{ab} \partial_d \xi^{(0)c} + \Gamma^{(0)c}{}_{db} \partial_a \xi^{(0)d} + \Gamma^{(0)c}{}_{ad} \partial_b \xi^{(0)d} + \partial_a \partial_b \xi^{(0)c}$, we obtain the second form of the variation
\begin{align}
    X_\xi \cdot \int_\Gamma \bar{\bm{\Theta}} = {} & \int_\Gamma \epsilon^{(0)ab} \Gamma^{(0)c}{}_{ad} \left(\xi^{(0)e} \partial_e \Gamma^{(0)d}{}_{bc} + \partial_b \xi^{(0)e} \Gamma^{(0)d}{}_{ec} + \partial_c \xi^{(0)e} \Gamma^{(0)d}{}_{be} - \Gamma^{(0)e}{}_{bc} \partial_e \xi^{(0)d} + \partial_b \partial_c \xi^{(0)d}\right) \bm{\epsilon}^{(0)} \notag \\
    & + \int_\Gamma \epsilon^{(0)ab} \Gamma^{(0)c}{}_{ad} \cdot \frac{1}{2} g^{(0)de} \left(- 2 g^{(0)}{}_{ce} D^{(0)}{}_b \xi^{(1)z} - 2 g^{(0)}{}_{be} D^{(0)}{}_c \xi^{(1)z} + 2 g^{(0)}{}_{bc} D^{(0)}{}_e \xi^{(1)z}\right) \bm{\epsilon}^{(0)} \notag \\
    = {} & - \int_\Gamma \xi^{(0)c} \Gamma^{(0)a}{}_{cb} R^{(0)} \epsilon^{(0)}{}_a{}^b \bm{\epsilon}^{(0)} - \int_\Gamma \epsilon^{(0)}{}_a{}^b R^{(0)} \partial_b \xi^{(0)a} \bm{\epsilon}^{(0)} + \int_\Gamma \epsilon^{(0)cd} \partial_b \xi^{(0)a} \partial_d \Gamma^{(0)b}{}_{ac} \bm{\epsilon}^{(0)} \notag \\
    & + \int_{\partial\Gamma} \Gamma^{(0)c}{}_{ad} \Gamma^{(0)d}{}_{ec} \xi^{(0)e} \mathrm{d} x^a + \int_{\partial\Gamma} \Gamma^{(0)c}{}_{ad} \partial_c \xi^{(0)d} \mathrm{d} x^a \notag \\
    & - \int_\Gamma \epsilon^{(0)ab} \Gamma^{(0)c}{}_{ad} g^{(0)de} \left(g^{(0)}{}_{ce} D^{(0)}{}_b \xi^{(1)z} + g^{(0)}{}_{be} D^{(0)}{}_c \xi^{(1)z} - g^{(0)}{}_{bc} D^{(0)}{}_e \xi^{(1)z}\right) \notag \\ 
    = {} & - \int_\Gamma \epsilon^{(0)}{}_a{}^b R^{(0)} D^{(0)}{}_b \xi^{(0)a} \bm{\epsilon}^{(0)} + \int_\Gamma \epsilon^{(0)cd} \partial_b \xi^{(0)a} \partial_d \Gamma^{(0)b}{}_{ac} + \int_{\partial\Gamma} \Gamma^{(0)c}{}_{ad} D^{(0)}{}_c \xi^{(0)d} \mathrm{d} x^a \notag \\
    & - \int_\Gamma \left(\epsilon^{(0)ab} \Gamma^{(0)c}{}_{ac} D^{(0)}{}_b \xi^{(1)z} + \epsilon^{(0)}{}_a{}^b \Gamma^{(0)a}{}_{bc} D^{(0)c} \xi^{(1)z}\right) \notag \\ 
    = {} & \int_\Gamma \left[\left(\epsilon^{(0)}{}_a{}^b D^{(0)}{}_b R^{(0)} + \epsilon^{(0)cd} \partial_b \partial_c \Gamma^{(0)b}{}_{ad}\right) \xi^{(0)a} + \left(\epsilon^{(0)}{}_a{}^b D^{(0)c} \Gamma^{(0)a}{}_{bc}\right) \xi^{(1)z}\right] \bm{\epsilon}^{(0)} - \int_{\partial\Gamma} R^{(0)} \xi^{(0)}{}_a \mathrm{d} x^a \notag \\
    & + \int_{\partial\Gamma} \epsilon^{(0)cd} \xi^{(0)a} \partial_d \Gamma^{(0)b}{}_{ac} \epsilon^{(0)}{}_{b a_1} \mathrm{d} x^{a_1} + \int_{\partial\Gamma} \Gamma^{(0)c}{}_{ad} D^{(0)}{}_c \xi^{(0)d} \mathrm{d} x^a - \int_{\partial\Gamma} g^{(0)}{}_{ad} g^{(0)bc} \Gamma^{(0)d}{}_{bc} \xi^{(1)z} \mathrm{d} x^a\,, 
\end{align}
where we used $\epsilon^{(0)bc} \Gamma^{(0)d}{}_{be} \Gamma^{(0)f}{}_{cd} \Gamma^{(0)e}{}_{fa} = 0$.

Comparing these two expressions allows us to extract nontrivial identities relating the geometric quantities. Matching the terms integrated over $\Gamma$ that are proportional to $\xi^{(0)a}$, we find
\begin{equation}\label{eq:DivStressTensorCI}
    \frac{1}{2} g^{(0)}{}_{ad} D^{(0)}{}_b D^{(0)}{}_c \mathcal{T}^{dbc} = \epsilon^{(0)}{}_a{}^b D^{(0)}{}_b R^{(0)} + \epsilon^{(0)cd} \partial_b \partial_c \Gamma^{(0)b}{}_{ad}\,.
\end{equation}
This identity captures the noncovariant contribution to the divergence of the stress tensor. Matching the terms integrated over $\Gamma$ proportional to $\xi^{(1)z}$, we obtain
\begin{equation}\label{eq:TrStressTensorCI}
    \frac{1}{2} g^{(0)}{}_{ab} D^{(0)}{}_c \mathcal{T}^{abc} = \epsilon^{(0)}{}_a{}^b D^{(0)c} \Gamma^{(0)a}{}_{bc}\,.
\end{equation}
This corresponds to the trace of the noncovariant part of the stress tensor. Finally, matching the boundary terms on $\partial\Gamma$ yields relations linking the stress tensor to the Noether charge. For terms involving $\xi^{(0)a}$
\begin{equation}\label{eq:DivPreStressTensor}
    \frac{1}{2} \xi^{(0)}{}_a D^{(0)}{}_c \mathcal{T}^{abc} \epsilon^{(0)}{}_{ba_1} = \frac{1}{2} \mathcal{T}^{abc} D^{(0)}{}_b \xi^{(0)}{}_a \epsilon^{(0)}{}_{ca_1} + R^{(0)} \xi^{(0)}{}_{a_1} - \epsilon^{(0)cd} \xi^{(0)a} \partial_d \Gamma^{(0)b}{}_{ac} \epsilon_{b a_1} - \Gamma^{(0)c}{}_{a_1 d} D^{(0)}{}_c \xi^{(0)d}\,,
\end{equation}
and for terms involving $\xi^{(1)z}$
\begin{equation}\label{eq:TrPreStressTensor}
    \frac{1}{2} g^{(0)}{}_{ab} \mathcal{T}^{abc} \epsilon^{(0)}{}_{c a_1} = g^{(0)}{}_{a_1d} g^{(0)bc} \Gamma^{(0)d}{}_{bc}\,.
\end{equation}
The former identity confirms that the Noether charge derived from our variational principle is consistent with the charge induced by the noncovariant part of the stress tensor, validating the results presented in the main text.

We have explicitly verified that all four identities hold for general two-dimensional metrics.
While these identities are ultimately intrinsic properties of the geometry itself, deriving them via brute-force algebraic manipulation tends to be technically heavy and conceptually opaque. By requiring consistency between the two variational expressions, we obtain them in a transparent and efficient manner.

\section{Derivation of Noether's Theorem for Topological Massive Gravity}\label{app:NoethersTheorem}

In the main text, we presented the Noether charge $H^{\text{Noether}}_{\xi}$ and stated three key consequences regarding its conservation, symmetry properties, and relation to the stress tensor. In this section, we provide the detailed derivations supporting these results. Although the gravitational Chern--Simons contributions are displayed explicitly where needed, the structural derivation of the Noether charge and anomalous relations uses only the variational form of the renormalized action and the transformation of its boundary terms. Thus, this part of the construction, including Eqs.~\eqref{eq:NoetherChargeDerivation}, \eqref{eq:HSigmaDiffDerivation}, \eqref{eq:NoetherCharge&StressTensorDerivation}, and \eqref{eq:nu&StressTensorDerivation}, is not tied to the special dynamics of TMG; the specific input of TMG enters in the explicit evaluation of the boundary forms.

We begin by recalling the general variation of the renormalized action, which decomposes into the bulk equations of motion, the variation of the boundary metric coupled to the stress tensor, and surface terms on the initial and final Cauchy slices:
\begin{equation}
    \delta S = - \frac{1}{16 \pi G} \int_M E^{\mu\nu} \delta g_{\mu\nu} \bm{\epsilon}^M - \frac{1}{4 \pi} \int_\Gamma T^{ab} \delta g^{(0)}{}_{ab} \bm{\epsilon}^{(0)} + \int_{\Sigma_f - \Sigma_i} (\bm{\Theta} - \mathrm{d} \bm{C})\,.
\end{equation}
When this variation is generated specifically by an asymptotic diffeomorphism $X_\xi$, the transformation properties of the Lagrangian and boundary terms allow for an alternative expression. Utilizing the definitions of the symmetry-induced boundary forms derived in \eqref{XvarL} and \eqref{Xvarl} of the main text, the variation of the action takes the following off-shell form \begin{equation}\label{eq:var_action_diffeo}
    X_\xi \cdot \delta S = \int_\Gamma \bm{\nu}_\xi + \int_{\Sigma_f - \Sigma_i} (\xi \cdot \bm{L} + \bm{\Xi}_\xi - \mathrm{d} \bm{\mu}_\xi)\,.
\end{equation}

We now proceed to rigorously define the Noether charge by examining the Lie derivative of the variation $\delta S$ in the pre-phase space. On the one hand, the Lie derivative acts on the symplectic structure as
\begin{align}\label{eq:LieDerivativeofVariationofActionOnShell}
    & \mathcal{L}_{X_\xi} \delta S = X_\xi \cdot \delta \delta S + \delta (X_\xi \cdot \delta S) \notag \\
    = {} & - \frac{1}{16 \pi G} \int_M \Big[X_\xi \cdot \delta \big(E^{\mu\nu} \delta g_{\mu\nu} \bm{\epsilon}^M\big) + \delta \big(E^{\mu\nu} (X_\xi \cdot \delta g_{\mu\nu}) \bm{\epsilon}^M\big)\Big] \notag \\
    & - \frac{1}{4 \pi} \int_\Gamma \Big[X_\xi \cdot \delta \big(T^{ab} \delta g^{(0)}{}_{ab} \bm{\epsilon}^{(0)}\big) + \delta \big(T^{ab} (X_\xi \cdot \delta g^{(0)}{}_{ab}) \bm{\epsilon}^{(0)}\big)\Big] + \int_{\Sigma_f - \Sigma_i} \Big[X_\xi \cdot \delta (\bm{\Theta} - \mathrm{d}\bm{C}) + \delta \big(X_\xi \cdot (\bm{\Theta} - \mathrm{d}\bm{C})\big)\Big]\,.
\end{align} On the other hand, substituting the diffeomorphism identity \eqref{eq:var_action_diffeo} and noting that $\bm{\nu}_\xi$ is configuration-independent, we have
\begin{equation}\label{eq:LieDerivativeofVariationofActionOffShell}
    \mathcal{L}_{X_\xi} \delta S = X_\xi \cdot \delta \delta S + \delta (X_\xi \cdot \delta S) = \delta \left[\int_{\Sigma_f - \Sigma_i} (\xi \cdot \bm{L} + \bm{\Xi}_\xi - \mathrm{d} \bm{\mu}_\xi)\right]\,.
\end{equation} Equating terms supported on Cauchy surfaces in these two expressions allows us to relate the contraction of the symmetry generator with the presymplectic form to an exact variation
\begin{equation}
    - X_\xi \cdot \delta \left[\int_\Sigma (\bm{\Theta} - \mathrm{d}\bm{C})\right] = \delta \left[\int_\Sigma X_\xi \cdot (\bm{\Theta} - \mathrm{d}\bm{C}) - (\xi \cdot \bm{L} + \bm{\Xi}_\xi - \mathrm{d} \bm{\mu}_\xi)\right]\,.
\end{equation} Recognizing the term $\delta [\int_\Sigma (\bm{\Theta} - \mathrm{d}\bm{C})]$ on the left as the presymplectic form $\Omega$, this equation states that $- X_\xi \cdot \Omega = \delta H_\xi$. This naturally identifies the quantity in the bracket on the right-hand side as the Hamiltonian generator of the symmetry, i.e., the Noether charge
\begin{equation}\label{eq:NoetherChargeDerivation}
    H^\text{Noether}_\xi = \int_\Sigma X_\xi \cdot (\bm{\Theta} - \mathrm{d}\bm{C}) - (\xi \cdot \bm{L} + \bm{\Xi}_\xi - \mathrm{d} \bm{\mu}_\xi)\,.
\end{equation} This completes the derivation of the expression \eqref{eq:NoetherCharge} for the Noether charge.

We now specialize this general charge formula to TMG by substituting the corresponding field variations. Using the decomposition
\begin{equation}
    X_\xi \cdot \bm{\Theta} - \xi \cdot \bm{L} - \bm{\Xi}_\xi =: \mathrm{d} \bm{Q}_\xi + \frac{1}{16 \pi G} E^{\mu\nu} \xi_\nu \bm{\epsilon}_\mu\,,
\end{equation} where $\bm{Q}_\xi = \frac{1}{32 \pi G} (\nabla^\nu \xi^\mu - \nabla^\mu \xi^\nu) \epsilon_{\mu\nu\mu_1} \mathrm{d} x^{\mu_1} + \frac{1}{32 \pi G \mu} \big[(- 4 R_{\mu\nu} + g_{\mu\nu} R) \xi^\nu + \nabla_\rho \xi^\sigma \Gamma^\rho{}_{\mu\sigma}\big] \mathrm{d} x^\mu$, the Noether charge becomes
\begin{equation}
    H^\text{Noether}_\xi = \frac{1}{16 \pi G} \int_\Sigma E^{\mu\nu} \xi_\nu \bm{\epsilon}_\mu + \int_{\partial\Sigma} (\bm{Q}_\xi - X_\xi \cdot \bm{C} + \bm{\mu}_\xi)\,.
\end{equation}

We now explicitly evaluate the Noether charge \eqref{eq:NoetherCharge} in the asymptotic limit $z \to 0$. The standard Einstein--Hilbert contribution under the considered asymptotic boundary conditions was detailed in \cite{FGWWZ}; we therefore focus on the gravitational Chern--Simons terms denoted by the subscript ``gCS''. Substituting the asymptotic expansions of the fields into the expression for $\bm{Q}_\xi$ and restricting to the boundary $\partial\Sigma$, we find
\begin{align}
    \bm{Q}_{\text{gCS}, \xi}|_{\partial\Sigma} = {} & \frac{1}{32 \pi G \mu} \big[(- 4 R_{\mu\nu} + g_{\mu\nu} R) \xi^\nu + \nabla_\rho \xi^\sigma \Gamma^\rho{}_{\mu\sigma}\big] \mathrm{d} x^\mu \notag \\
    = {} & \frac{1}{32 \pi G \mu} \Big[4 \Delta g_{ab} \xi^{(0)b} - 2 \Delta g \xi^{(0)}{}_a - z g^{(0)bd} \Gamma^{(0)c}{}_{ab} g_{zd} \xi^{(0)}{}_c + 2 z g_{za} \xi^{(1)z} \notag \\
        & \phantom{\frac{1}{32 \pi G \mu} \Big[} - z \xi^{(0)b} D^{(0)}{}_a g_{zb} - z D^{(0)}{}_b g_{za} \xi^{(0)b} + 2 z D^{(0)b} g_{zb} \xi^{(0)}{}_a - z g_{zb} D^{(0)b} \xi^{(0)}{}_a \notag \\
        & \phantom{\frac{1}{32 \pi G \mu} \Big[} - R^{(0)} \xi^{(0)}{}_a - \Gamma^{(0)b}{}_{ab} \xi^{(1)z} - D^{(0)}{}_a \xi^{(1)z} + \Gamma^{(0)c}{}_{ab} D^{(0)}{}_c \xi^{(0)b} + \frac{1}{z} \partial_z \Delta \xi_a\Big] \mathrm{d} x^a\,.
\end{align} Similarly, the contraction of the symmetry generator with the boundary symplectic potential yields
\begin{align}
    & X_\xi \cdot \bm{C}_\text{gCS}|_{\partial\Sigma} \notag \\
    = {} & \frac{1}{32 \pi G \mu} X_\xi \cdot \left(- 2 z g^{(0)bc} g_{zc} \delta g^{(0)}{}_{ab} + z \delta g_{za} - z \log z \delta g_{za}\right) \mathrm{d} x^a + \frac{1}{32 \pi G \mu} \frac{1}{4} \mathcal{T}^{abc} \left(X_\xi \cdot \delta g^{(0)}{}_{ab}\right) \epsilon^{(0)}{}_{ca_1} \mathrm{d} x^{a_1} \notag \\
    = {} & \frac{- 2}{32 \pi G \mu} z g^{(0)bc} g_{zc} \left(D^{(0)}{}_a \xi^{(0)}{}_b + D^{(0)}{}_b \xi^{(0)}{}_a - 2 g^{(0)}{}_{ab} \xi^{(1)z}\right) \mathrm{d} x^a + \frac{1}{32 \pi G \mu} \frac{1}{2} \mathcal{T}^{abc} \left(D^{(0)}{}_b \xi^{(0)}{}_a - g^{(0)}{}_{ab} \xi^{(1)z}\right) \epsilon^{(0)}{}_{ca_1} \mathrm{d} x^{a_1} \notag \\
    & + \frac{z}{32 \pi G \mu} \left(\frac{1}{z^2} \partial_z \Delta \xi_a + \frac{1}{z} D^{(0)}{}_a \xi^{(1)z} + D^{(0)}{}_b g_{za} \xi^{(0)b} + g_{zb} D^{(0)}{}_a \xi^{(0)b}\right) \mathrm{d} x^a - \frac{1}{32 \pi G \mu} z \log z (X_\xi \cdot \delta g_{za}) \mathrm{d} x^a \notag \\
    = {} & \frac{- 2}{32 \pi G \mu} z g_{zb} \left(D^{(0)}{}_a \xi^{(0)b} + D^{(0)b} \xi^{(0)}{}_a\right) \mathrm{d} x^a + \frac{1}{32 \pi G \mu} \frac{1}{2} \mathcal{T}^{abc} \left(D^{(0)}{}_b \xi^{(0)}{}_a\right) \epsilon^{(0)}{}_{ca_1} \mathrm{d} x^{a_1} \notag \\
    & + \frac{1}{32 \pi G \mu} \left(\frac{1}{z} \partial_z \Delta \xi_a + z D^{(0)}{}_b g_{za} \xi^{(0)b} + z g_{zb} D^{(0)}{}_a \xi^{(0)b}\right) \mathrm{d} x^a \notag \\
    & + \frac{1}{32 \pi G \mu} \left(4 g_{za_1} \xi^{(1)z} - \frac{1}{2} g^{(0)}{}_{ab} \mathcal{T}^{abc} \xi^{(1)z} \epsilon^{(0)}{}_{ca_1} + D^{(0)}{}_{a_1} \xi^{(1)z}\right) \mathrm{d} x^{a_1} - \frac{1}{32 \pi G \mu} z \log z (X_\xi \cdot \delta g_{za}) \mathrm{d} x^a\,.
\end{align} Combining these contributions with the boundary term $\bm{\mu}_\xi$, the total Noether charge in the Chern--Simons sector takes the form
\begin{align}
H^\text{Noether}_{\text{gCS}, \xi} = {} & \frac{1}{16 \pi G} \int_\Sigma E^{\mu\nu}_\text{gCS} \xi_\nu \bm{\epsilon}_\mu + \int_{\partial\Sigma} (\bm{Q}_{\text{gCS}, \xi} - X_\xi \cdot \bm{C}_\text{gCS} + \bm{\mu}_{\text{gCS}, \xi}) \notag \\
    = {} & \frac{1}{16 \pi G} \int_\Sigma E^{\mu\nu}_\text{gCS} \xi_\nu \bm{\epsilon}_\mu \notag \\
    & + \int_{\partial\Sigma} \frac{1}{16 \pi G \mu} \left[2 \Delta g_{ab} \xi^{(0)b} - \Delta g \xi^{(0)}{}_a + z \left(\xi^{(0)}{}_a D^{(0)b} g_{zb} - \xi^{(0)b} D^{(0)}{}_b g_{za} - \xi^{(0)b} D^{(0)}{}_a g_{zb}\right)\right] \mathrm{d} x^a \notag \\
    & - \int_{\partial\Sigma} \frac{1}{32 \pi G \mu} \frac{1}{2} \xi^{(0)}{}_a D^{(0)}{}_c \mathcal{T}^{abc} \epsilon^{(0)}{}_{ba_1} \mathrm{d} x^{a_1} + \int_{\partial\Sigma} \frac{1}{32 \pi G \mu} \left[z D^{(0)}{}_a \left(g_{zb} \xi^{(0)b}\right) - 2 D^{(0)}{}_a \xi^{(1)z}\right] \mathrm{d} x^a \notag \\
    = {} & \frac{1}{16 \pi G} \int_\Sigma E^{\mu\nu}_\text{gCS} \xi_\nu \bm{\epsilon}_\mu - \frac{1}{2 \pi} \int_{\partial\Sigma} T^{ab}_\text{gCS} \xi^{(0)}{}_b \epsilon^{(0)}{}_{aa_1} \mathrm{d} x^{a_1}\,,
\end{align}
where in the last step we used the identities \eqref{eq:DivPreStressTensor} and \eqref{eq:TrPreStressTensor} to relate the geometric terms to the stress tensor, and we dropped the total derivative terms assuming that $\partial\Sigma$ is smooth and has no boundary. This calculation explicitly demonstrates that the Noether charge derived from the renormalized action agrees with the charge generated by the holographic stress tensor.

Based on the above results, we now examine the conservation of the Noether charge for asymptotic symmetries that preserve the boundary condition \eqref{gFGcond}, i.e., for which $\xi^{(0)a}$ is a boundary conformal Killing vector. The change of the Noether charge between two Cauchy surfaces $\Sigma_f $ and $\Sigma_i$ is given by
\begin{align}\label{eq:HSigmaDiffDerivation}
    H^\text{Noether}_\xi|_{\Sigma_f - \Sigma_i} = {} & \int_{\Sigma_f - \Sigma_i} X_\xi \cdot (\bm{\Theta} - \mathrm{d}\bm{C}) - (\xi \cdot \bm{L} + \bm{\Xi}_\xi - \mathrm{d} \bm{\mu}_\xi) \notag \\
    = {} & \int_{\Sigma_f - \Sigma_i} X_\xi \cdot (\bm{\Theta} - \mathrm{d}\bm{C}) - \left[X_\xi \cdot \delta S - \int_\Gamma \bm{\nu}_\xi\right] \notag \\
    = {} & \int_\Gamma \bm{\nu}_\xi + \frac{1}{4 \pi} \int_\Gamma T^{ab} (X_\xi \cdot \delta g^{(0)}{}_{ab}) \bm{\epsilon}^{(0)} + \frac{1}{16 \pi G} \int_M E^{\mu\nu} (X_\xi \cdot \delta g_{\mu\nu}) \bm{\epsilon}^M \notag \\
    \approx {} & \int_\Gamma \bm{\nu}_\xi\,,
\end{align}
where we used the condition $X_\xi \cdot\delta g^{(0)}{}_{ab} = 0$. Therefore, the Noether charge does not depend on the choice of the Cauchy surface up to a configuration-independent anomaly. This establishes the first conclusion \eqref{eq:HSigmaDiff} from Noether's theorem.

The second conclusion \eqref{eq:EOMTransformation} of Noether's theorem follows from comparing the bulk contributions in the two expressions for $\mathcal{L}_{X_\xi}\delta S$ given in \eqref{eq:LieDerivativeofVariationofActionOnShell} and \eqref{eq:LieDerivativeofVariationofActionOffShell}. That is,
\begin{equation}
    - \frac{1}{16 \pi G} \int_M \Big[X_\xi \cdot \delta \big(E^{\mu\nu} \delta g_{\mu\nu} \bm{\epsilon}^M\big) + \delta \big(E^{\mu\nu} (X_\xi \cdot \delta g_{\mu\nu}) \bm{\epsilon}^M\big)\Big] = 0\,.
\end{equation}
From this we can infer that the EOMs transform under the asymptotic symmetry as a Lie derivative: \begin{equation}\label{eq:EOMTransformationDerivation}
    X_\xi \cdot \delta E_{\mu\nu} = \xi^\rho \nabla_\rho E_{\mu\nu} + E_{\mu\rho} \nabla_\nu \xi^\rho + E_{\nu\rho} \nabla_\mu \xi^\rho \equiv \mathcal{L}_\xi E_{\mu\nu}\,,
\end{equation}
which confirms the result \eqref{eq:EOMTransformation}.

Finally, we elucidate the relationship between the results of Noether's theorem and the holographic stress tensor by comparing the two distinct methods of computing the variation $X_\xi \cdot \delta S$. Starting from the renormalized variational principle \eqref{variation}, the on-shell variation under a general asymptotic diffeomorphism $\xi$ can be written as
\begin{align}
    X_\xi \cdot \delta S = {} & - \frac{1}{16 \pi G} \int_M E^{\mu\nu} (X_\xi \cdot \delta g_{\mu\nu}) \bm{\epsilon}^M - \frac{1}{4 \pi} \int_\Gamma T^{ab} (X_\xi \cdot \delta g^{(0)}{}_{ab}) \bm{\epsilon}^{(0)} + \int_{\Sigma_f - \Sigma_i} X_\xi \cdot (\bm{\Theta} - \mathrm{d} \bm{C}) \nn \\
    = {} & \frac{1}{8 \pi G} \int_M \nabla_\nu E^{\mu\nu} \xi_\mu \bm{\epsilon}^M - \frac{1}{16 \pi G} \int_{\Gamma + \Sigma_f - \Sigma_i} E^{\mu\nu} \xi_\nu \bm{\epsilon}_\mu \notag \\
    + & \frac{1}{2 \pi} \int_\Gamma \left(D^{(0)b} T_{ab} \xi^{(0)a} + g^{(0)ab} T_{ab} \xi^{(1)z}\right) \bm{\epsilon}^{(0)} + \frac{1}{2 \pi} \int_{\Sigma_f - \Sigma_i} \mathrm{d} \left(T^{ab} \xi^{(0)}{}_b \epsilon^{(0)}{}_{aa_1} \mathrm{d} x^{a_1}\right)+ X_\xi \cdot (\bm{\Theta} - \mathrm{d} \bm{C})\,.
\end{align}
This expression must match term by term with the geometric identity \eqref{eq:var_action_diffeo}. Equating the integrals over the conformal boundary $\Gamma$ gives the anomaly relation
\begin{equation}\label{eq:nu&StressTensorDerivation}
    \int_\Gamma \bm{\nu}_\xi = - \frac{1}{16 \pi G} \int_\Gamma E^{\mu\nu} \xi_\nu \bm{\epsilon}_\mu + \frac{1}{2 \pi} \int_\Gamma \left(D^{(0)b} T_{ab} \xi^{(0)a} + g^{(0)ab} T_{ab} \xi^{(1)z}\right) \bm{\epsilon}^{(0)}\,,
\end{equation}
which identifies the configuration-independent form $\bm{\nu}_\xi$ as the source of the nonconservation of the boundary stress tensor, thereby encoding the holographic gravitational and Weyl anomalies. Similarly, matching the contributions on the Cauchy surfaces yields the identity \begin{equation}\label{eq:NoetherCharge&StressTensorDerivation}
    \int_\Sigma X_\xi \cdot (\bm{\Theta} - \mathrm{d} \bm{C}) - (\xi \cdot \bm{L} + \bm{\Xi}_\xi - \mathrm{d} \bm{\mu}_\xi) = \frac{1}{16 \pi G} \int_\Sigma E^{\mu\nu} \xi_\nu \bm{\epsilon}_\mu - \frac{1}{2 \pi} \int_{\partial\Sigma} T^{ab} \xi^{(0)}{}_b \epsilon^{(0)}{}_{aa_1} \mathrm{d} x^{a_1}\,.
\end{equation}
Recalling the definition of the Noether charge \eqref{eq:NoetherChargeDerivation}, we see that the charge derived from the renormalized action coincides exactly with the charge obtained from the boundary stress tensor. Crucially, the derivations of \eqref{eq:nu&StressTensorDerivation} and \eqref{eq:NoetherCharge&StressTensorDerivation} rely only on the variational structure and symmetry transformations; they do not require the explicit, lengthy expression of the stress tensor.

For a general diffeomorphism $\xi$, the result in \eqref{eq:HSigmaDiffDerivation} can further be evaluated using \eqref{eq:nu&StressTensorDerivation} as
\begin{align}
    H^\text{Noether}_\xi|_{\Sigma_f - \Sigma_i} \approx {} & \frac{1}{2 \pi} \int_\Gamma \left(D^{(0)b} T_{ab} \xi^{(0)a} + g^{(0)ab} T_{ab} \xi^{(1)z}\right) \bm{\epsilon}^{(0)} + \frac{1}{2 \pi} \int_\Gamma T^{ab} (D^{(0)}{}_b \xi^{(0)}{}_a - \xi^{(1)z} g^{(0)}{}_{ab}) \bm{\epsilon}^{(0)} \notag \\
    = {} & \frac{1}{2 \pi} \int_\Gamma D^{(0)b} \left(T_{ab} \xi^{(0)a}\right) \bm{\epsilon}^{(0)} = - \frac{1}{2 \pi} \int_{\partial\Sigma_f - \partial\Sigma_i} T^{ab} \xi^{(0)}{}_b \epsilon^{(0)}{}_{aa_1} \mathrm{d} x^{a_1}\,,
\end{align}
which is consistent with \eqref{eq:NoetherCharge&StressTensorDerivation}.

\section{Derivation of Covariant Phase Space Formalism for Topological Massive Gravity}\label{app:cps}

In this section, we provide the detailed derivation of the conserved charge within the covariant phase space (CPS) formalism and compare it with the Noether charge.

In the CPS formalism \cite{Tachikawa:2006sz,Cheng:2015nwe,Jiang:2019qvd}, one starts from the bulk Lagrangian $\bm{L}$ \eqref{BulkLagrangian} with the variation
\begin{align}
    \delta \bm{L} = -\frac{1}{16\pi G} E^{\mu\nu} \delta g_{\mu\nu}\bm{\epsilon}^M + \mathrm{d}\bm{\Theta}\,,
\end{align}
and defines the current $\bm{J}_\xi$ associated with a diffeomorphism generator $\xi$
\begin{equation}\label{CPS-Current}
    \bm{J}_\xi := X_\xi \cdot \bm{\Theta} - \xi \cdot \bm{L} - \bm{\Xi}_\xi = \mathrm{d} \bm{Q}_\xi + \frac{1}{16 \pi G} E^{\mu\nu} \xi_\nu \bm{\epsilon}_\mu\,,
\end{equation}
where $\bm{\Xi}_\xi$ accounts for the noncovariant variation of the Chern--Simons term. On shell, $\bm{J}_\xi \approx \mathrm{d} \bm{Q}_\xi$ and hence $\mathrm{d} \bm{J}_\xi \approx 0$, confirming the conservation law.

To analyze the charge variation, we consider the difference between the variation and the Lie derivative of the bulk presymplectic potential, denoted by $\bm{\Pi}_\xi$
\begin{equation}
    \bm{\Pi}_\xi := \delta_\xi \bm{\Theta} - \mathcal{L}_\xi \bm{\Theta}= - \frac{1}{32 \pi G \mu} (\delta_\xi \Gamma^\rho{}_{\mu\sigma} - \mathcal{L}_\xi \Gamma^\rho{}_{\mu\sigma}) \delta \Gamma^\sigma{}_{\nu\rho} \mathrm{d} x^\mu \wedge \mathrm{d} x^\nu = - \frac{1}{32 \pi G \mu} \partial_\mu \partial_\sigma \xi^\rho \delta \Gamma^\sigma{}_{\nu\rho} \mathrm{d} x^\mu \wedge \mathrm{d} x^\nu\,.
\end{equation}
Here the Lie derivative of a noncovariant quantity is defined by treating it as a tensor with the same index structure. $\bm{\Pi}_\xi$ and the variation of the boundary term $\bm{\Xi}_\xi$ differ by an exact form $\mathrm{d} \bm{\Sigma}_\xi$:
\begin{equation}
    \mathrm{d} \bm{\Sigma}_\xi := \bm{\Pi}_\xi - \delta \bm{\Xi}_\xi = \mathrm{d}\big(\!- \frac{1}{32 \pi G \mu} \partial_\rho \xi^\sigma \delta \Gamma^\rho{}_{\mu\sigma} \mathrm{d} x^\mu\big)\,.
\end{equation}
Using Cartan's formula $\mathcal{L}_\xi \bm{\Theta} = X_\xi \cdot \mathrm{d}\bm{\Theta} + \mathrm{d}(X_\xi \cdot \bm{\Theta})$ on the spacetime manifold, the variation of the current can be rewritten as
\begin{align}
    \delta \bm{J}_\xi = {} & \delta (X_\xi \cdot \bm{\Theta}) - \xi \cdot \mathrm{d} \bm{\Theta} - \delta \bm{\Xi}_\xi + \frac{1}{16 \pi G} E^{\mu\nu} \delta g_{\mu\nu} (\xi \cdot \bm{\epsilon}^M) \notag \\
    = {} & \delta (X_\xi \cdot \bm{\Theta}) - [\mathcal{L}_\xi \bm{\Theta} - \mathrm{d}(\xi \cdot \bm{\Theta})] - \delta \bm{\Xi}_\xi + \frac{1}{16 \pi G} E^{\mu\nu} \delta g_{\mu\nu} (\xi \cdot \bm{\epsilon}^M) \notag\\
    = {} & \delta (X_\xi \cdot \bm{\Theta}) - (\delta_\xi \bm{\Theta} - \bm{\Pi}_\xi) + \mathrm{d}(\xi \cdot \bm{\Theta}) - \delta \bm{\Xi}_\xi + \frac{1}{16 \pi G} E^{\mu\nu} \delta g_{\mu\nu} (\xi \cdot \bm{\epsilon}^M) \notag\\
    = {} & - X_\xi \cdot \bm{\Omega} + \mathrm{d}(\xi \cdot \bm{\Theta} + \bm{\Sigma}_\xi) + \frac{1}{16 \pi G} E^{\mu\nu} \delta g_{\mu\nu} (\xi \cdot \bm{\epsilon}^M) \,,
\end{align}
where $\bm{\Omega} = \delta \bm{\Theta}$ is the presymplectic form. This relation identifies the integrable CPS charge variation as $\delta \bm{Q}'_\xi$, where
\begin{equation}
    \bm{Q}'_\xi = \bm{Q}_\xi - \bm{C}'_\xi\,, \quad\text{with}\quad
    \delta \bm{C}'_\xi = \xi \cdot \bm{\Theta} + \bm{\Sigma}_\xi\,.
\end{equation}
The modified charge $\bm{Q}'_\xi$ satisfies the fundamental CPS Hamiltonian equation $\delta\mathrm{d}\bm{Q}'_\xi \approx - X_\xi \cdot \bm{\Omega}$. Despite the ambiguities in choosing $\bm{\Xi}_\xi$ and $\bm{\Sigma}_\xi$ up to exact forms and total variations, these ambiguities do not affect $\bm{Q}'_\xi$ itself.

Finally, we explicitly verify that the CPS charge variation matches the variation of the Noether charge derived in \eqref{eq:NoetherCharge}. The Einstein--Hilbert part is well-known to agree, so we focus on the gravitational Chern--Simons contributions proportional to $1/\mu$. Expanding the Chern--Simons charge $\bm{Q}_\xi$ near the boundary gives \begin{align}
    \delta \bm{Q}_{\text{gCS}, \xi}|_{\partial\Sigma} = {} & \frac{1}{32 \pi G \mu} \big[(R \delta g_{\mu\nu} - g_{\mu\nu} R^{\rho\sigma} \delta g_{\rho\sigma} - 4 \delta R_{\mu\nu} + g_{\mu\nu} g^{\rho\sigma} \delta R_{\rho\sigma}) \xi^\nu + (\nabla_\rho \xi^\sigma \delta \Gamma^\rho{}_{\mu\sigma} + \Gamma^\rho{}_{\mu\sigma} \delta \Gamma^\sigma{}_{\nu\rho} \xi^\nu)\big] \mathrm{d} x^\mu \notag \\
    = {} & \frac{1}{32 \pi G \mu} \big[4 \delta \Delta g_{ab} \xi^{(0)b} - 2 \delta \Delta g \xi^{(0)}{}_a - z g^{(0)bd} \Gamma^{(0)c}{}_{ab} \delta g_{zd} \xi^{(0)}{}_c + 2 z \delta g_{za} \xi^{(1)z} \notag \\
    & \phantom{\frac{1}{32 \pi G \mu} \big[} - z \xi^{(0)b} D^{(0)}{}_a \delta g_{zb} - z D^{(0)}{}_b \delta g_{za} \xi^{(0)b} + 2 z D^{(0)b} \delta g_{zb} \xi^{(0)}{}_a - z \delta g_{zb} D^{(0)b} \xi^{(0)}{}_a\big] \mathrm{d} x^a\,.
\end{align}
The variation of the correction term $\bm{C}'_\xi$ evaluates to \begin{align}
    & \left.\delta \bm{C}'_{\text{gCS}, \xi}\right|_{\partial\Sigma} = \frac{1}{32 \pi G \mu} \big[2 g^{\rho\sigma} (R_{\nu\rho} \delta g_{\mu\sigma} - R_{\mu\rho} \delta g_{\nu\sigma}) \xi^\nu + (- \nabla_\rho \xi^\sigma \delta \Gamma^\rho{}_{\mu\sigma} + \Gamma^\rho{}_{\mu\sigma} \delta \Gamma^\sigma{}_{\nu\rho} \xi^\nu)\big] \mathrm{d} x^\mu \notag \\
    = {} & \frac{1}{32 \pi G \mu} \left(- z g^{(0)bd} \Gamma^{(0)c}{}_{ab} \delta g_{zd} \xi^{(0)}{}_c - 2 z \delta g_{za} \xi^{(1)z} - z \xi^{(0)b} D^{(0)}{}_a \delta g_{zb} + z \xi^{(0)b} D^{(0)}{}_b \delta g_{za} + z \delta g_{zb} D^{(0)b} \xi^{(0)}{}_a\right) \mathrm{d} x^a\,.
\end{align}
Combining these results and integrating by parts (note that $\partial\Sigma$ is smooth and has no boundary so that the integral of total derivative terms vanishes by the Stokes theorem), the total variation of the CPS charge is
\begin{align}
    & \delta \bm{Q}'_{\text{gCS}, \xi}|_{\partial\Sigma} = \left.\left(\delta \bm{Q}_{\text{gCS}, \xi} - \delta \bm{C}'_{\text{gCS}, \xi}\right)\right|_{\partial\Sigma} \notag \\
    = {} & \frac{1}{16 \pi G \mu} \left(2 \delta \Delta g_{ab} \xi^{(0)b} - \delta \Delta g \xi^{(0)}{}_a + z D^{(0)b} \delta g_{zb} \xi^{(0)}{}_a - z D^{(0)}{}_b \delta g_{za} \xi^{(0)b} - z \xi^{(0)b} D^{(0)}{}_a \delta g_{zb}\right) \mathrm{d} x^a \notag \\
    & + \frac{1}{16 \pi G \mu} \left[z D^{(0)}{}_a (\delta g_{zb} \xi^{(0)b})  - z \delta g_{zb} \left(D^{(0)}{}_a \xi^{(0)b} + D^{(0)b} \xi^{(0)}{}_a - 2 \delta_a{}^b \xi^{(1)z}\right)\right] \mathrm{d} x^a \,.
\end{align} Comparing this with the variation of the Noether charge obtained in \eqref{eq:NoetherCharge}, we confirm that
\begin{equation}\label{eq:NoetherCharge&CPSChargeDerivation}
    \int_{\partial\Sigma} \delta \bm{Q}'_\xi \approx \delta H^{\text{Noether}}_{\xi}\,.
\end{equation}
Note that the identification relies on the conformal Killing equations for $\xi^{(0)a}$.

\makeatletter
\let\auto@bib@innerbib\@empty
\makeatother

\end{document}